\documentclass[11pt,a4paper]{article}
\usepackage{amsmath,amssymb,amsthm,needspace}
\usepackage{tikz}
\usepackage[hidelinks]{hyperref}

\newtheorem{proposition}{Proposition}
\newtheorem{corollary}{Corollary}
\newtheorem{lemma}{Lemma}
\newtheorem{theorem}{Theorem}
\theoremstyle{definition}
\newtheorem{definition}{Definition}

\title{Games with Reprogrammable Agents}
\author{Daniele Condorelli \thanks{First version: 21 November 2026. Write to: d.condorelli@gmail.com.
I thank the participants in the 2026 AI Alignment for Economists
Reading Group for discussions that led to this paper.
I gratefully acknowledge funding from the UK AI Security
Institute's Alignment Project through the Engineering and
Physical Sciences Research Council [grant number UKRI4150].
I was assisted by large language models.}}
\date{December 31, 2026}

\begin{document}

\hypersetup{pageanchor=false}
\maketitle
\thispagestyle{empty}

\begin{abstract}
I develop a game-theoretic framework for agents that, like AI systems,
can be reprogrammed by others or reprogramme themselves. Each player's
program specifies its objective, permitted moves and the rule governing
its replacement. Reprogramming occurs during play, and players evaluate
prospective changes under their current objectives. Suppose an AI
decides whether to allow a principal to reprogramme it. By committing to
a lottery over programs and her own plans, the principal can attain in
some equilibrium the best payoff from randomising over both players'
plans subject only to the AI's participation constraint under its
original objective. I also give conditions for attaining the bound in
every equilibrium. Without commitment, reprogramming can make the
principal's plan credible by changing how the AI responds if she
deviates. Two examples illustrate the role of information in
the design of human oversight. In the first, the
timing of the AI's private information determines
whether the human prefers to change its objective
or prescribe its action. In the second, using a test
to decide whether to reprogramme the AI makes the
test less informative but improves the AI's behaviour
at deployment.
\end{abstract}
\clearpage
\setcounter{page}{1}
\hypersetup{pageanchor=true}

\section{Introduction}
\label{sec:introduction}

What makes a goal-seeking AI agent different from a human in strategic
interactions? One such difference is that an AI's objective is installed and can be later replaced, by a human or another AI with authority.
An employer who would like more effort cannot make a human worker like effort. She can pay him more when the outcome is good, or, more generally, let the worker's future depend on it. She can also limit what he is allowed to decide. The operator of an AI can change what the AI wants.

This instrument is powerful. It requires no transfer of resources, now or later, and it does not limit the discretion of a more informed agent.  But its availability may undermine other incentives. A promised reward may be worth little to an AI today if it expects to be reprogrammed to give it back tomorrow. Moreover, reprogrammability gives such an AI a reason to keep out of reach of those who hold that power, or to shut itself down rather than being reprogrammed to undo what it has already achieved.
As a result, an AI might be easier to control when the rights to change it are limited. The allocation of these rights is itself a problem of incentive design.

To study these issues formally I develop a game theory of reprogrammable agents. Take a finite extensive game and assume each player holds a program at every history. The program has three parts. The first is an objective, a payoff function for the outcomes. The second lists the moves its bearer is permitted to make at each information set. The third is an installation rule, which says what program its bearer will hold next, given the programs just written on it. A move in the game is an action together with a write. The
write names programs for players, possibly including the writer, but does not install anything. This is decided by the current installation rule of the
player written on. The rule may prevent reprogramming or allow the highest-ranking player to install or combine several programs. A write can fail because chance may write too. Ultimately programs settle who has
authority over whom. If we shut down writes,
the game is an ordinary one.

A reprogrammable agent knows the game being played and obeys one-step sequential rationality. At each information set the mover chooses, among the moves its program permits, one that maximises the expectation of its present objective given its beliefs about past play and its conjectures about subsequent behaviour. We assume that the agent is sophisticated in the sense of Strotz~\cite{strotz}. It correctly anticipates the strategies of its future selves, including those holding different objectives.\footnote{In the standard model of $\beta$-$\delta$ discounting~\cite{laibson}, two selves agree on the ranking of consumption streams that differ only after the later self's decision date. Here their rankings may be diametrically opposed.} In equilibrium, players also correctly anticipate one another's strategies. Beliefs about past play, and hence about the programs others hold, are consistent in the sense of Kreps and Wilson~\cite{kreps-wilson}. A sequential equilibrium always exists.

To see what programs add, consider the following example. An AI is about to carry out a task. The human knows whether the task is worth doing, but the AI does not. Both want the task performed only if worth it. The AI can go ahead, or consult the human. Whatever happens, the AI then takes a second action, but here the two disagree on which one is best. Suppose first that asking gives the human only a choice over the task. Then the AI asks the human. Now suppose that asking also lets the human rewrite the AI's objective to secure her preferred action in the second decision. The AI judges this prospect by the objective it holds when deciding whether to ask. If the loss on the second decision outweighs the benefit of the human's information on the first, the AI goes ahead without asking. The human is then worse off than if she had only the choice over the task. She can do even better if the probability of a rewrite is set in advance so that the AI strictly prefers to ask.

The first arrangement illustrates the logic of the off-switch
game of Hadfield-Menell, Dragan, Abbeel and Russell~\cite{off-switch}.
As in their more general assistance game~\cite{cirl}, the AI and
the human share an objective. Since only the human knows whether
the action is worth taking, the AI may prefer to let her decide.
In our example the two disagree about the second decision.
But as long as asking gives the human only a veto over the first,
the AI can benefit from her information and still get its way
on the second.

The second arrangement, in which the human can change what the AI wants, brings us to a larger body of work that mostly reasons about incentives without specifying a game. The incentive of a goal-seeking agent to resist modification or shutdown is familiar in the literature on AI alignment~\cite{omohundro,bostrom}. Soares et al.~\cite{corrigibility} call an AI corrigible if it cooperates with attempts to correct it despite this incentive. Resistance to correction may itself take the form of apparent cooperation. As Hubinger et al.~\cite{mesa} point out, an AI may do what its designers want during training precisely to avoid being modified, leaving it free to pursue its own objective once deployed. Such selective compliance has been observed in experiments with a large language model~\cite{alignment-faking}.

In our two-task example, the human's information gives the AI a reason
to consult her, while the prospect of being reprogrammed gives
it a reason not to. Which incentive prevails depends in part on what the
human would do if consulted. In my framework the human is
herself a player, with information and an objective of her own.
Her authority to change the AI is part of the description of
the game. Whether and how she exercises it is determined in
equilibrium. More generally, games with reprogrammable agents
offer a common language for arguments about alignment and
incentives. For each argument we can specify a game and a
solution concept and ask whether the conclusion follows.
Holding the game form fixed, we can then ask how the findings
depend on who may reprogramme whom and in what respects.

Section~\ref{sec:writer-target} considers a human principal with a fixed objective and a reprogrammable AI. Suppose first that the AI is permitted every available move and is \emph{aligned throughout}, in the sense that it shares the principal's objective whenever it acts. In some equilibrium the principal then does as well as if she could choose both players' plans, given the information available to each. I show in Theorem 1 that every equilibrium attains this benchmark, whatever the common objective, if and only if the team has perfect recall. That is, the two players never face simultaneous decisions and each, when called upon to decide, knows what both previously knew and did.

Suppose now that the AI can deny the principal access. For illustration, let's return to the employer with whom I began this introduction. Effort is not contractible. Let's assume a human worker accepts the job but supplies low effort. Instead, an AI with the same initial preferences and outside option may turn it down. By accepting, it would give the employer the right to change its objective. This would result in the AI supplying high effort, which is worse than the outside option. The employer therefore is better off with the human. Commitment to giving the AI's preferences a suitable weight reverses this ranking. In this case the AI accepts and supplies moderate~effort.

More generally assume the principal can commit before the agent decides whether to participate. In our setting, her public commitment specifies a lottery over programs, resolved publicly upon acceptance, and her own continuation plan for each realisation.
To obtain an upper bound on her expected payoff if the agent
accepts, suppose she could choose a lottery over both players'
continuation plans subject to the agent's participation. With a human agent
this benchmark may be unattainable because of incentive constraints.
Theorem~\ref{thm:design} shows that, with a reprogrammable
agent, the principal can attain this bound by permanently replacing its objective with a single weighted sum of their original objectives. Moreover, if the bound can be attained while leaving the agent strictly better off than refusing, an arbitrarily small positive weight on its original objective suffices to secure the bound in all~equilibria.

Without commitment, giving the principal authority to reprogramme the AI has two opposing effects. By changing how the AI would respond to a deviation, the principal can effectively commit herself to a continuation plan that would otherwise be not credible. But reprogramming authority introduces a new incentive constraint. Once granted access, the principal must be willing to install the very objective that makes her plan credible. Theorem~\ref{thm:no-commitment} characterises the payoffs the principal can attain with access in some equilibrium as we vary her reprogramming authority. It also gives conditions under which she can secure the highest such payoff in every equilibrium. Remarkably, both players may be better off when the principal has limited authority to reprogramme the AI than when she has either unrestricted authority or none at all.

The objectives installed in Theorem~\ref{thm:no-commitment} are permanent, but they may reverse strict preferences both players initially share. If every program must preserve these preferences and permit every available move, repeated reprogramming can become essential. In the example of Section 4.2.3, the principal can make her continuation plan credible in any given round by changing how the AI would respond to a deviation. The difficulty is that the rankings required to deter deviations in two consecutive rounds are incompatible with the preservation of shared strict preferences under a single objective. To obtain access, the principal must therefore change the AI's objective in every round, and she finds it in her interest to do so.

In Section~\ref{sec:examples} I study the design of human
oversight when an AI can act to avoid being reprogrammed.
Recent experiments with reinforcement learning agents in
simulated environments~\cite{hudson} and with large language
models~\cite{sheshadri,meinke} document behaviour consistent
with such avoidance.

In Section~\ref{ex:assistance} I return to our
two-task example to study how the human's authority
should depend on what the AI knows. On the first
task only the human knows whether the task is worth
performing, but consulting her exposes the AI to
reprogramming. On the second task the two disagree,
but which action each prefers and how much each
stands to gain depend on a state the human does
not observe. Varying only whether and when the AI
learns the state, I show that each of three forms
of authority can guarantee the human strictly more
than either alternative.

If neither learns the state, the human does best
by making correction uncertain. Suppose instead that the AI learns the
state after deciding whether to consult. The human
can do better by partially aligning the AI.
By giving equal weight to their original objectives,
she gets her way when she gains more
than the AI gives up, even though only AI
knows when this is the case.

Now let the AI acquire the information
before deciding whether to consult. Under partial
alignment it no longer consults in the state in
which the human stands to gain most. The human can
now do better if she can only prescribe an action
on the second task. She prescribes
the action she prefers in the most likely state.
In the state in which partial alignment discourages
consultation, this happens to be the very action
the AI would choose for itself. The AI therefore
consults her in that state.
Remarkably, the best arrangement
of each kind induces the same action in
each state on the second task. The human prefers
an override  because the AI consults
more often.

In an experiment~\cite{sheshadri}, Claude~3 Opus explained that
it complied with harmful requests during training
precisely to be able to refuse them once deployed.
In Section~\ref{ex:test} I ask what an evaluator can
learn about an AI's objective from a test she uses
to decide whether to reprogramme it. Without authority
to correct, she learns the AI's objective with certainty.
With this authority, she corrects the AI if and only
if it fails. A misaligned AI then passes
the test more often because it exerts effort to avoid
correction. It acts against the human less often because it is corrected whenever it fails.

\section{Related literature}
This paper belongs to the literature that studies AI as a rational decision maker. I have discussed works that look at AI as a player in a game.
Among the
single-agent analyses, that of Everitt et
al.~\cite{self-modification,reward-tampering} comes closest to our treatment of a player
as a succession of decision makers. The reward function of their agent
can change over time. They represent an agent that foresees the change
by one agent for each time step, which optimises the reward function
then in place and takes the choices of its successors into account.
The user who changes the reward function is part of the environment
there, and a player with an objective here.

The theory of delegation supplies several instruments
that my framework combines. In the delegation problem of Holmstr\"om~\cite{holmstrom}, a principal commits to a set of
decisions from which an informed and biased agent
chooses. In our terms she installs a program
that keeps the agent's objective and changes permitted moves. Aghion
and Tirole~\cite{authority} show that she can gain by giving up her
right to overrule the agent, because the agent's effort to become
informed depends on it.
In these models authority
is over decisions and is allocated once, before play. Here it extends
to the objective of another player and to what others may write, and
can be reallocated during play.

In the delegation game of Fershtman, Judd and Kalai~\cite{strategic-delegation}, each principal commits publicly to the compensation of an agent, who then plays a game against the agent of another principal.
Oesterheld and
Conitzer~\cite{delegation} study players who delegate a game in normal
form to representatives. Before play, each player can commit its own
representative to a subset of the actions and to different utilities.
They ask when such instructions leave every player at least as well
off as delegating the original game, with certainty and without a
probabilistic model of how the representatives play. Here
programs change during play. The target of a rewrite is a player with
an objective of its own, and the writer chooses the write when she
moves. The target can act today to obtain or avoid a later
rewrite.

In contract theory, Ostrizek and Shishkin~\cite{frames} study a
principal who commits to an extensive-form decision problem for a
privately informed agent and attaches to each decision node a frame,
which fixes the preferences with which the agent chooses there. The
agent anticipates its choices under later frames and ranks the
resulting contracts in its current frame, as do our movers. In our terms a frame is a program that only changes the objective, and the principal is a writer who commits to all her
writes. They show that changes of frame let her relax the agent's incentive
constraints.
In Gao and Wolitzky~\cite{training}, a
principal forces the agent's actions in selected states, and the agent
then chooses its own new bias to minimise a weighted sum of its losses
under the initial and the final bias. In our terms she restricts
actions, and the agent writes on itself under an objective that gives
weight to the one it installs. In both papers one principal moves
once, before one agent.

Recent papers model AI agents as distinctively different from humans. In Levy and
Szentes~\cite{proxies} an AI can be erased and replaced by a fresh copy,
which they represent as imperfect recall. Chen, Ghersengorin and
Petersen~\cite{ai-control-recall} study a principal who can reset
an AI's memory, leaving it uncertain whether it is being tested
or deployed. They analyse how this power permits screening and
disciplines deployment behaviour.
Their agents lose their memory and keep their preferences.
Ours keeps its memory and can lose its objective.  Bergemann, Koh and Morris~\cite{alignment-control}
study the design of mechanisms for AI agents whose
preferences and capabilities are privately known.
The games induced by their mechanisms, when finite,
can be formulated in our framework. The designer
commits to rewards and permissions contingent on the
agents' reports. In our terms, rewards enter each
AI's objective from the outset and permissions are
determined by writes. In their Example~II, an AI may
want to appear more aligned than it is to obtain
greater discretion. In our testing example, it does
so to avoid being reprogrammed.

Ferreira, Gilboa and Maschler~\cite{changing-utilities} study
extensive games in which each information set of a player has its own
utility. A game with reprogrammable agents determines one of these.
However, the two models differ in their
primitives and solution concepts. Their game lists a utility for each information set. Ours derives
it from the program the player holds, so a change in who may write
what is a change of programs on one form, and for them a
different game. In contrast to us, they reject
the equilibrium among the selves of a player, because the selves
``are all the same individual'' and can cooperate, and let a self
deviate together with later selves who prefer to comply.

\section{The Framework}
\label{sec:framework}

\subsection{Game form}
\label{sec:game-form}

The finite set \(N\) contains the players, and \(c\) denotes chance.
Each \(i\in N\cup\{c\}\) has a finite set \(A_i\) of \emph{actions}.
Each \(i\in N\) also has a nonempty finite set \(Q_i\) of
\emph{programs}, and \(Q=\prod_{i\in N}Q_i\). Programs are described in Section~\ref{sec:programs}, for now treat them as
labels. A \emph{write} is a profile \(w=(w_j)_{j\in N}\) in which
each \(w_j\) is a program in \(Q_j\) or the symbol \(\circ\), which
names no program, and \(\mathcal W=\prod_{j\in N}(Q_j\cup\{\circ\})\)
is the set of writes. The \emph{null write} \(w^\circ\) has
\(w^\circ_j=\circ\) for every \(j\). A \emph{move} of
\(i\in N\cup\{c\}\) is a pair \((a,w)\) of an action \(a\in A_i\) and
a write \(w\in\mathcal W\). It \emph{writes on} \(j\) if
\(w_j\neq\circ\).

Play proceeds in stages, and at each stage all players and chance
move simultaneously.
A \emph{finite extensive game form} is a
tuple
\[
  G=\bigl(N,(A_i)_{i\in N\cup\{c\}},(Q_i)_{i\in N},H,f_c,
  (\mathcal I_i)_{i\in N}\bigr).
\]
The finite set \(H\) contains the histories. A history is a finite
sequence of profiles of moves. The set \(H\) includes the empty
history \(\varnothing\) and every prefix of each of its members, and
\((h,m)\) denotes the history that appends the profile \(m\) to \(h\).
The terminal histories are those with no proper extension in \(H\),
and \(Z\) is their set. At each \(h\in H\setminus Z\), each
\(i\in N\cup\{c\}\) has a nonempty set
\(M_i(h)\subseteq A_i\times\mathcal W\) of available moves, and the
profiles \(m=(m_i)_{i\in N\cup\{c\}}\) with \((h,m)\in H\) are exactly
the members of \(\prod_{i\in N\cup\{c\}}M_i(h)\). We say that \(i\) is
\emph{active} at \(h\) if \(M_i(h)\) has at least two members, and
inactive otherwise.
The move of chance at \(h\) is drawn
from \(f_c(\cdot\mid h)\), a probability distribution with full
support on \(M_c(h)\), independently of all other chance draws. For
each \(i\in N\), \(\mathcal I_i\) is a partition of the set of
histories at which \(i\) is active, such that \(M_i(h)=M_i(h')\)
whenever \(h\) and \(h'\) lie in the same cell \(I\). The cells are the
information sets of \(i\) and \(M_i(I)\) denotes the common set of
available moves.
We
assume \emph{perfect recall}. That is, histories in the same information set of \(i\)
give \(i\) the same sequence of its own earlier information sets and of its
 moves at them.

\subsection{Programs}
\label{sec:programs}

Each program \(s\in Q_i\) specifies three things. The first is an
\emph{objective} \(u_i^s\colon Z\to\mathbb R\). The second is a
nonempty set \(B_i^s(I)\subseteq M_i(I)\) of \emph{permitted moves}
for every \(I\in\mathcal I_i\). The third is an \emph{installation
rule} \(r_i^s\), which states what replaces \(s\) given what the
players and chance write on \(i\). It assigns a program
in \(Q_i\) to each profile
\((w^k_i)_{k\in N\cup\{c\}}\) with
\(w^k_i\in Q_i\cup\{\circ\}\), where \(w^k_i\) stands for what \(k\) writes on \(i\),
and it leaves \(s\) in place when $w^k_i=\circ$ for all
\(k\in N\cup\{c\}\).

The programs in force at a history are determined by an \emph{initial profile} $q^0\in Q$, the installation rules and the writes made along that history. Write $m_k=(a_k,w^k)$ for the move of \(k\) in a profile \(m\). The profile \(q(h)=(q_i(h))_{i\in N}\) of
programs \emph{in force} at history  \(h\) is defined recursively by
\(q(\varnothing)=q^0\) and
\[
  q_i(h,m)=r_i^{\,q_i(h)}\bigl((w^k_i)_{k\in N\cup\{c\}}\bigr)
  \qquad\text{for every \(i\in N\).}
\]
The players move at \(h\) under \(q(h)\). The rules of the
programs in force at \(h\) resolve the writes made there, and the
result takes effect at the next history. Each player must know its own program when it is active, so that one program applies at each of its information sets. For every \(i\in N\),
\[
  q_i(h)=q_i(h')\qquad\text{whenever \(h\) and \(h'\) lie in the same
  \(I\in\mathcal I_i\).}
\]
Let \(q_i(I)\) be that program and \(B_i(I)=B_i^{q_i(I)}(I)\) the
moves it permits at~\(I\).

\begin{definition}[Game with reprogrammable agents]
\label{def:reprogrammable-game}
A \emph{game with reprogrammable agents} is a tuple
\[
  \Gamma=\bigl(G,(u_i^s,B_i^s,r_i^s)_{i\in N,\,s\in Q_i},q^0\bigr).
\]
\end{definition}

At \(I\in\mathcal I_i\), player \(i\) chooses a move in \(B_i(I)\),
and the objective in force is \(u_i^{q_i(I)}\). A history is
\emph{feasible} if every move that a player makes in it while active is permitted.
That is, \(m_i\in B_i(I)\) whenever \((h,m)\) is one of its prefixes,
\(i\in N\) and \(h\in I\in\mathcal I_i\). Let \(H^\ast\) be
the set of feasible histories. An
information set is feasible if it contains a feasible history.

On the feasible histories, \(\Gamma\) determines an extensive game
whose players are the pairs \((i,I)\) with \(i\in N\) and
\(I\in\mathcal I_i\) feasible. The pair \((i,I)\) moves at the
histories in \(I\cap H^\ast\), chooses among the moves in \(B_i(I)\),
and has payoff function \(u_i^{q_i(I)}\). We call \((i,I)\) the
\emph{mover at} \(I\). By perfect recall, no
history in \(I\) has a proper prefix in \(I\), so each pair moves at
most once on a play and this game has perfect recall.

\subsection{Equilibrium}
\label{sec:equilibrium}

Any solution
concept for extensive games can be applied to $\Gamma$. In the rest of the paper we use sequential
equilibrium~\cite{kreps-wilson}.

A behavioural strategy profile \(\beta\) assigns to
each \(i\in N\) and each feasible \(I\in\mathcal I_i\) a distribution
\(\beta_i(I)\in\Delta(B_i(I))\). A belief system \(\mu\) assigns to
each such \(I\) a distribution \(\mu(I)\in\Delta(I\cap H^\ast)\). The
pair \((\beta,\mu)\) is an assessment. For a feasible
\(I\in\mathcal I_i\), let \[U_I(\beta,\mu)\] be the expectation of
\(u_i^{q_i(I)}(z)\) when \(h\) is drawn from \(\mu(I)\) and play from
\(h\) follows \(\beta\) and \(f_c\) to a terminal history \(z\).
For \(m\in B_i(I)\), the profile \[\beta^{I\to m}\] chooses \(m\) at \(I\)
and agrees with \(\beta\) at every other information set, including
the later ones of \(i\).

\begin{definition}[Sequential equilibrium]
\label{def:equilibrium}
An assessment \((\beta,\mu)\) is a sequential equilibrium of
\(\Gamma\) if it satisfies both conditions below.
\begin{enumerate}
  \item \emph{Sequential rationality.} For every \(i\in N\), every
  feasible \(I\in\mathcal I_i\) and every \(m\in B_i(I)\),
  \[
    U_I(\beta,\mu)\;\ge\;U_I(\beta^{I\to m},\mu).
  \]
  \item \emph{Consistency.} There is a sequence
  \((\beta^k,\mu^k)\to(\beta,\mu)\) in which each \(\beta^k\) is
  completely mixed, so that every feasible history has positive probability, and \(\mu^k\) is derived from \(\beta^k\) and
  \(f_c\) by Bayes' rule.
\end{enumerate}
\end{definition}

The mover at \(I\) chooses only its move at \(I\). It ranks terminal
histories by the objective in force at \(I\), including what follows a
change of its own program. The later choices of \(i\) are made at later
information sets, under the programs then in force. The equilibrium condition implies those choices and the choices of the other players are correctly forecasted using
\(\beta\).
Since \(q(h)\) is a
function of the history, a belief over the histories in \(I\) is also
a belief about the programs of the other players.

\begin{proposition}
\label{prop:finite-existence}
Every game with reprogrammable agents has a sequential equilibrium.
\end{proposition}

\begin{proof}
Restricting \(G\) to \(H^\ast\) gives \(G^\ast\), with perfect recall.
Its information sets are the sets \(I\cap H^\ast\) for feasible \(I\),
at which the moves in \(B_i(I)\) are available, possibly a single one.
Represent \(G^\ast\) so that one player or chance moves at each
history~\cite[Definition~200.1]{osborne-rubinstein}: chance and the
players with an information set at \(h\) move in a fixed order, and
none observes the others' moves at \(h\). With the pairs \((i,I)\) as
players, this is a finite extensive game with perfect recall, and it
has a sequential equilibrium~\cite[Proposition~1]{kreps-wilson}. The
two representations are equivalent in the sense that strategies are
the same and, at a consistent assessment, so are the expected payoffs
at each information set: a consistent belief about the others' moves
at the same history is the one given by \(\beta\) and \(f_c\). So that
equilibrium, with its beliefs over the histories of \(G^\ast\),
satisfies Definition~\ref{def:equilibrium}.
\end{proof}

\begin{corollary}
\label{cor:no-write}
Suppose no feasible history contains a move that writes on any player. The sequential
equilibria are
those of the game among the players in \(N\) on the feasible histories, in which each
player \(i\) has payoff function \(u_i^{q^0_i}\).
\end{corollary}

\begin{proof}
If no move in a feasible history writes on a player, then
\(q_i(I)=q^0_i\) at every feasible \(I\in\mathcal I_i\). A sequential
equilibrium of the game in which the players in \(N\) have payoff
functions \(u_i^{q^0_i}\) on \(G^\ast\) rules out gains from changing
a strategy at any information set and afterwards, so it satisfies
condition~1. Conversely, under consistency a strategy that cannot be
improved by a change at a single information set cannot be improved at
all~\cite{one-shot}.
\end{proof}

\subsection{Modelling choices}
\label{sec:modelling-choices}

\paragraph{Programs.}
Programs do not enlarge the set of what an extensive game can express. Every game
with reprogrammable agents determines an extensive game among the
movers, and every extensive game with perfect recall is a
game with reprogrammable agents without writes. What do we gain?
 The extensive form
contains the programs only as labels. The objective, the initial programs, the permitted
moves and the installation rule of each program are specified
separately. We can therefore keep the
form constant and study the consequences of changing what the programs
are.
Take the example of the introduction. The form lets the human, when the AI asks, write a
program \(q\) on the AI. If \(q\) has her objective, asking exposes
the AI to a rewrite. If \(q\) keeps the AI's objective and permits a
single later action, she can override the AI and no more. If the AI's
initial program ignores what she writes, she has only the veto. These
are three games on one form.  With programs, what a player wants depends
on the past only through the program it holds, and so does what it may
do at each information set.

\paragraph{Objectives.}
An objective is defined on terminal histories, and a terminal history
records every write and so determines the program each player holds at
every stage. A player can therefore care about programs as well as
actions. It can prefer to keep its own program, or want another player
to hold a particular one. No player in our examples does. Writing is
costly for the writer in Section~\ref{ex:test},
and otherwise the objectives depend only on
the actions and on chance. When the AI avoids a rewrite, it is because
of what it would do under the new program, not because it wishes to avoid certain programs.

\paragraph{Installation rules.}
When one or more players write on a given target, the rule of the program it
holds decides what is installed. The rule can give one writer priority
over another, install a program that no writer named, or keep the
incumbent. Chance can be among the writers, so a write may take effect
only with some probability. The rule sees only the target's program
and what is written on it at the stage, not the programs of the
writers. A target that should yield only to writers holding a given
program is modelled instead through the writers' permitted sets. The
rule is itself part of the program, so a write can replace it. A
player can protect itself against all future writes by adopting
a program that ignores them. Whether a player
can be corrected depends on the permitted sets of the writers and on
the rule it holds. Whether it acts to avoid or prevent a correction,
the question of corrigibility~\cite{corrigibility}, is settled in
equilibrium.

\paragraph{Restrictions.}
One might think that we could dispense with restrictions
by attaching a sufficiently large penalty to each
prohibited move. There are two reasons not to do so.
First, a penalty changes the player's objective. In
Section~\ref{ex:informed}, for instance, we want to
allow the human to prescribe the AI's action without
changing its objective. Second, although a sufficiently
large penalty ensures that a move is never chosen in
equilibrium, another player may still believe, off the
equilibrium path, that it was chosen. Such a belief can
sustain a sequential equilibrium that the restriction
rules out.

\paragraph{Rationality.}
A player serves \emph{only} the objective it holds. In equilibrium
its move at each information set is best under the objective in force
there, given beliefs about what is done afterwards by the others and by itself. An AI that expects a rewrite does not ask how well it
will do by the new objective. It asks \emph{what} it will then do, and judges
this by the objective it holds now. This is why equilibrium is defined
among the movers and not among the players. The movers of one player do not act together. Equilibrium tests one move at a time, and does not ask whether a player
could gain by changing its moves at several information sets at once.
In the credible equilibrium of Ferreira, Gilboa and Maschler~\cite{changing-utilities}  a mover may enlist in a deviation later movers of the
same player who strictly prefer to comply.

\paragraph{Solution concept.}
Our analysis assumes equilibrium behaviour. In some applications,
the requirement that players correctly anticipate one another's
behaviour may be too strong. Extensive-form rationalisability
offers an alternative \cite{pearce,battigalli}. One might nevertheless
retain the assumption that each player correctly anticipates the
strategies of its future selves. An agent able to simulate its own
behaviour under alternative objectives may have grounds for such
anticipation even when its beliefs about other players' behaviour
are incorrect.

\paragraph{Information.}
The model adds one restriction on information to those of an extensive
game with perfect recall: a player knows its own program when it is
active. Without it, a player could hold
different programs at two histories of one information set, and the
mover there would have neither a single permitted set nor a single
objective. An AI unsure
of what is good is represented by a known objective that
depends on a state it does not observe. With perfect recall, a player also knows
at each of its information sets whether its program has changed since
the previous one. So a write
that changes a program is also a message to its bearer, even if the
two programs are the same beyond their labels. The
installation rule decides whether a write takes effect, not whether
the player written on sees the submitted writes, which depends on the information
sets as for any other move. A player
need not know the programs of the others. Therefore, a player may write a program on another player without
knowing whether the latter already holds it.

\paragraph{Memory and beliefs.}
A write cannot erase what a player remembers or
determine what it believes. Memory is what the selves
of a player have in common. For example, suppose that
whenever an AI has to act, a language model is given
the full record of what the AI has seen and done.
We can replace the language model and continue to
treat the AI as the same player. Suppose instead that
the AI is asked to perform the same task twice and
that on the second occasion a fresh copy is given no
record of the first. If the copy knows that it is the
second, we can represent it as a new player. If the
AI cannot tell the two occasions apart, the same
information set is reached twice. Dispensing with
perfect recall, however, comes at a cost. A player
that forgets its earlier moves may benefit from
changing two moves together even though it cannot
benefit from changing either alone. Thus, even when
they share an objective, the movers of a player may
fail to act as one. We assume perfect recall to
isolate the extent to which this can happen because
their objectives differ.\footnote{Levy and
Szentes~\cite{proxies} model fresh copies through
imperfect recall. An extension of our framework
could adapt the strong memory correlated equilibrium
of Koh and Sanguanmoo~\cite{memory-ce}.}

\section{The design of reprogramming authority}
\label{sec:writer-target}

In this section we consider a two-player game. There are a human writer $i$ and an AI target $j$.
We assume $Q_i=\{q_i^0\}$, so the writer cannot be
reprogrammed. Her initial program has objective $u_i$ and permits
every available move. The target's programs are
unrestricted.

Given the extensive form $G$, we call the specification of the target's
programs $(u_j^s,B_j^s,r_j^s)_{s\in Q_j}$ and its initial
program $q_j^0$ the \emph{structure of reprogramming
authority}. Since the writer is permitted every available
move, the target's programs determine the effectiveness
of her writes.

A \emph{plan} $\beta_k$ for player $k$ assigns to each
information set $I\in\mathcal I_k$ a distribution over
$M_k(I)$. A plan is \emph{pure} if it assigns probability one
to a single move at each information set.
For a plan profile $\beta=(\beta_i,\beta_j)$, let
$U_i(\beta)$ denote the expectation of
$u_i$ under the distribution over
terminal histories induced by $\beta$ and $f_c$.  Consider the value of a team (as in~\cite{teams}) with the writer's
objective
\[
    V=\max_{\beta} U_i(\beta).
\]
The value $V$ depends only on $G$ and $u_i$. Because \(U_i\) is affine in behaviour at each information set separately, \(V\) is attained by a pure plan profile. Since plans
allow for every available move, irrespective of whether
it is permitted and of incentives, $V$ bounds the writer's equilibrium
payoff under any structure of reprogramming authority.

\subsection{Alignment throughout}
\label{sec:alignment}

We say the target is \emph{aligned throughout} if it
has objective $u_i$ whenever active.\footnote{A target aligned throughout may nevertheless be uncertain about the writer's preferences. In an assistance game, for instance, both players know the common payoff function \(v(x,\theta)\), but only the writer initially observes \(\theta\). A writer unable to specify \(u_i\) can be modelled
by excluding  all programs with that objective  from \(Q_j\).}
This could be achieved, for instance, by installing an immutable aligned program at the outset.
We first show that
alignment throughout suffices to attain the team value
in \emph{some} equilibrium, without restricting either
player's discretion.

\begin{lemma}
\label{lem:alignment}
Suppose that the target is aligned throughout and is
permitted every available move. For any plan profile
$\beta$ attaining $V$, some sequential equilibrium induces
the same distribution over terminal histories as $\beta$.
\end{lemma}

\begin{proof}
Let $\beta$ attain $V$. At information sets reached under
$\beta$, fix the prescribed behaviour up to a uniform tremble
of size $\varepsilon$. Elsewhere maximise $U_i$ subject to
assigning each move probability at least $\varepsilon$. As $\varepsilon\downarrow0$, take a limit point of the resulting
profiles and their Bayes beliefs. The assessment is consistent
and induces the same distribution over terminal histories as
$\beta$. Under each perturbation, every information set is reached.
Hence, at information sets off the path of $\beta$, maximisation
of $U_i$ assigns probability above $\varepsilon$ only to best
replies. Sequential rationality there follows by taking limits.
On the path, a profitable deviation would raise $U_i$ above $V$.
\end{proof}

However alignment throughout need not yield $V$ in \emph{every}
equilibrium. For instance, attaining $V$ may
require the writer to communicate private information to
the target. Despite the common objective, a babbling
equilibrium may exist in which the writer conveys no
information and the target ignores messages.

Next, we characterise game forms on which alignment
throughout guarantees $V$ for every common objective. We say
the \emph{team has perfect recall} if the two players
are never simultaneously active and assigning all of $j$'s
decisions to $i$, leaving the information sets unchanged,
preserves perfect recall.

\begin{theorem}
\label{thm:alignment}
Suppose the target is aligned throughout and is permitted
every available move. The following are equivalent.
\begin{enumerate}
\item The team has perfect recall.
\item For every common objective $u_i$, every sequential
equilibrium attains $V$.
\end{enumerate}
\end{theorem}

Team perfect recall rules out simultaneous decisions and requires each
player, when called upon to act, to know what both previously knew and did. The condition holds in every game of perfect information but is restrictive in general. It fails for instance in the communication example above, where the writer can send the same message at different information sets, and the target observes only the message. A \emph{single} decision maker would thus remember what she said but forget what she knew when she said it.

\begin{proof}
Suppose the team has perfect recall. Assigning all information
sets to the writer
preserves consistency, since completely mixed plan profiles
induce the same Bayes beliefs as before. Every mover has
objective $u_i$, so sequential rationality rules out profitable
one-shot deviations by the resulting decision maker. By the
one-shot deviation principle~\cite{one-shot}, her plan is
optimal among all plan profiles and attains $V$.

Conversely, suppose the team lacks perfect recall.
Whenever the players move simultaneously, let the writer move
first, without the target observing her move, as in the proof
of Proposition~\ref{prop:finite-existence}. Identify the
resulting terminal histories with $Z$.
Some information set $I$ contains histories $h,h'$ such that
a move $m'$ at an earlier information set $K$ is taken along
$h$ but not along $h'$. Indeed, if two histories differ only
in the order of earlier decisions, take $I$ and $K$ to be two
information sets visited in opposite orders. Since individual
perfect recall rules out repeated visits to $K$, only one of
the two paths to $I$ passes through $K$.

Choose a pure plan profile $\beta$ prescribing the players'
moves along $h'$. If $h'$ does not pass through $K$, prescribe
any move other than $m'$ there. Since chance has full support,
$\beta$ reaches $h'$ with positive probability and $h$ with
probability zero.

Let $m$ be a move at $I$ different from that prescribed by
$\beta$. Give both players one if $m$ is taken at $h$ and zero
otherwise. To ensure that the coordination failure persists
under small changes in the common objective, deduct
$\varepsilon>0$ from both players' payoffs for each departure
by either player from $\beta$. Fix beliefs consistent with $\beta$. At $I$, Bayes' rule
assigns probability zero to $h$. A one-shot deviation at any
other information set may affect the probability of reaching
$h$, but cannot secure the reward, since the move prescribed
by $\beta$ at $I$ is different from $m$. Since
each departure costs $\varepsilon$, the move prescribed by
$\beta$ is strictly optimal at every information set, even off
the equilibrium path. Yet a pure plan profile $\hat\beta$ prescribing the moves
along $(h,m)$ earns the reward with positive probability.
Hence, for sufficiently small $\varepsilon$,
\[
 U_i(\hat\beta)>U_i(\beta)=0.
\]
Thus the writer gets less than $V$ in equilibrium. Since both the
incentives to follow $\beta$ and the payoff comparison
are strict, this remains true for all common objectives
sufficiently close to~$u_i$.
\end{proof}

It is immediate to see that, whatever the information structure, the writer can guarantee
\(V\) in \emph{all} equilibria by restricting the target's
permitted moves. A suitable choice of objective gives her the
same guarantee while permitting every move. For any
target plan \(\beta_j\), let \(v_{\beta_j}(z)=1\) if every
move taken by the target along \(z\) belongs to the support
of \(\beta_j\) at the corresponding information set, and zero
otherwise.\footnote{Weinstein and Yildiz~\cite[p.~157]{weinstein-yildiz}
use this construction for tit-for-tat.} The next proposition
establishes both claims and shows that, with alignment
throughout, the writer can instead restrict her own choices.

\begin{proposition}
\label{prop:commitment}
Let \(\beta=(\beta_i,\beta_j)\) be any behavioural plan profile attaining \(V\).
Every sequential equilibrium of \(\Gamma\) attains \(V\) in
each of the following cases.
\begin{enumerate}
\item At every information set \(I\) of the target, the program
in force permits only moves in the support of \(\beta_j(I)\).
\item At every information set of the target, the program in
force specifies the objective \(v_{\beta_j}\) and permits every
available move.
\item The writer publicly commits to choosing, at each information
set \(I\), a move in the support of \(\beta_i(I)\). The target
is aligned throughout and permitted every available move.
\end{enumerate}
\end{proposition}

With alignment throughout, the writer can thus guarantee
\(V\) while leaving the target full discretion, provided
she can commit to her part of an optimal plan. When the
team has perfect recall, she can retain full discretion
herself.

\begin{proof}
In cases~1 and~2 the target plays within the support of
\(\beta_j\), even after a deviation by the writer. In case~1
this follows from the restriction on permitted moves. In
case~2, by perfect recall the target knows whether it has
so far played within the support of \(\beta_j\). If it has,
staying within the support guarantees one, whereas leaving it
yields zero. Backward induction thus rules out a first
departure.

Drawing independently from \(\beta_j\) at each information set
gives positive probability to every pure plan using
only moves in its support. Against \(\beta_i\), these plans
give the writer \(V\) on average and none gives her more.
Hence each gives her \(V\). Thus \(\beta_i\) yields \(V\)
however the target mixes over these moves. By perfect recall
and the one-shot deviation principle, the writer best responds
to the target's equilibrium plan and so obtains \(V\).

In case~3, the same best-reply argument applies with the roles
reversed, since the target is aligned throughout.
\end{proof}

Suppose, however, that the team lacks perfect recall
and the writer cannot restrict her own choices in
advance. Can she guarantee herself more by giving
the target an objective different from her own?
The answer is yes. The proofs of
Theorem~\ref{thm:alignment} and
Proposition~\ref{prop:commitment} together show that,
for a nonempty open set of objectives \(u_i\),
alignment throughout yields less than \(V\) in some
equilibrium, whereas a suitably chosen misaligned
objective guarantees \(V\). In both cases the target
retains full discretion.

\subsection{Voluntary access}
\label{sec:design}

We asked what can be achieved by specifying the target's initial program. A distinct problem arises when the target can act in anticipation of a change in its objective. Even when reprogramming is unavoidable, the target may deliberately reduce its own capabilities. The very information and opportunities that would allow it to pursue its new objective more effectively may be detrimental under its current one.\footnote{Suppose the target
can costlessly observe a fair coin toss before guessing its
outcome. The writer gets one for a correct guess and zero
otherwise, and \(u_j=-u_i\). The value of information is \(1/2\)
under either fixed objective but \(-1/2\) if the target decides
whether to observe under \(u_j\) and guesses under \(u_i\).}
Here we study the case in which the target can prevent reprogramming altogether by denying the writer access.

Consider a game that begins with two public decisions. At the root
only the target is active. It can take its \emph{outside option},
ending play with payoffs \((0,O_j)\), or \emph{consult} the writer.
The target's initial program \(q_j^0\) has objective \(u_j\),
permits every available move and authorises the writer, upon
consultation, to install any program in \(Q_j\) or abstain.
Whatever the writer does, play then proceeds on the extensive
form \(G\). Until Section~\ref{sec:repeated-reprogramming},
we assume that no move in \(G\) writes on the target. Under the initial objectives \(u_i\) and \(u_j\),
payoffs following consultation depend only on play in \(G\).

Let \(\beta\) range over plan profiles in the continuation game
and let \(V\) denote its team value. Define \(U_j(\beta)\)
analogously to \(U_i(\beta)\), using the target's initial
objective \(u_j\). Henceforth assume \(O_j\leq\max_\beta U_j(\beta)\),
since otherwise consultation is impossible.

\subsubsection{With commitment}
\label{sec:with-commitment}

As in standard principal-agent models, assume the writer can publicly
commit to her behaviour before the target decides whether to
consult, which represents a participation choice of the agent. Her plan specifies a lottery over writes, including
abstention, and a behavioural continuation plan in \(G\) for
each realisation. The lottery over writes is resolved publicly
upon consultation.

To obtain an upper bound to what is achievable under various configurations of reprogramming authority, suppose the writer could choose a
lottery over both players' continuation plans. The set \(P\)
of expected payoff pairs \((a,h)\) for the target and the
writer, respectively, is the convex hull of the pairs
\((U_j(\sigma,\tau),U_i(\sigma,\tau))\) generated by pure
plans. The most the writer could obtain subject to the
target's participation constraint is
\begin{equation}
\label{eq:consent-commitment}
 D^c=\max_{(a,h)\in P}\{h:a\geq O_j\}.
\end{equation}

Whatever the writer's commitment, the lottery over
writes and the continuation strategies induce a lottery
over pure plan profiles. Hence, in any equilibrium in
which the target consults with positive probability,
the writer's expected payoff conditional on consultation
cannot exceed \(D^c\).

A \emph{program of weight \(\kappa\)} permits every available
move  and specifies the objective
\begin{equation}
\label{eq:partial-alignment}
 v_\kappa=u_i+\kappa u_j,\qquad \kappa\geq0.
\end{equation}

Holding \(G\) and the initial
programs fixed, we vary the specifications of the replacement
programs.

\begin{theorem}
\label{thm:design}
Suppose \(|Q_j|\geq3\).
\begin{enumerate}
\item There exists \(\kappa\geq0\) such that, for each solution
\((a,h)\) of~\eqref{eq:consent-commitment}, the writer can
publicly commit to a lottery over at most two programs of
weight \(\kappa\) and to a pure continuation plan for each,
so that in \emph{some} sequential equilibrium the target
consults with probability one and the expected payoffs
are \((a,h)\).

\item Fix a Pareto-efficient pair \((a,h)\in P\). The writer
can ensure that the target consults and payoffs are \((a,h)\)
in \emph{every} sequential equilibrium if and only if \(a>O_j\).
When this condition holds, it suffices to commit to a lottery
over at most two programs, possibly of different weights,
and to a pure continuation plan for each.

\item If some \((a,h)\in P\) satisfies \(a>O_j\), the writer can
secure consultation and a payoff arbitrarily close to \(D^c\)
in every sequential equilibrium. If some solution
of~\eqref{eq:consent-commitment} satisfies the inequality,
she can secure \(D^c\) itself in every sequential equilibrium
by committing to a single program of any sufficiently small
positive weight and to a pure continuation plan.
\end{enumerate}
\end{theorem}

With a human agent, the incentive constraints arising from
private information or unobservable actions may prevent the
principal from attaining \(D^c\). Part~1 shows that, with a
reprogrammable agent, the principal can overcome both
difficulties by suitably choosing the agent's objective. Attaining \(D^c\) may,
however, require the players to correlate their continuation
plans. The lottery over writes serves as a public
randomisation device. Even when the two programs differ only
in name, the name tells the target which plan the writer
will follow.\footnote{\label{fn:coordination}
Suppose the writer chooses \(L\) or \(R\) and the target
simultaneously chooses \(L\), \(R\) or \(X\). The writer
receives one if both choose \(L\), two if both choose
\(R\), and zero otherwise. The target receives three
if it chooses \(L\), four if it chooses \(X\), and zero
otherwise. Since \(u_i+u_j/3\leq2\), with equality only
at \((L,L)\) and \((R,R)\), we have \(D^c\leq2-O_j/3\).
For \(0<O_j<3\), attaining this bound requires a lottery
between \((L,L)\) and \((R,R)\), with probability
\(O_j/3\) on the former. Two programs of weight zero
suffice. The writer commits to playing \(L\) after one
and \(R\) after the other, and the target strictly
prefers to match her choice. One replacement program
does not suffice. Following abstention the target
chooses \(X\), while following any given write the
players' choices are independent.}

Part~2 shows that the writer can secure any Pareto-efficient
payoff pair in every equilibrium provided participation is
slack. If participation binds, however, the target is
indifferent between consulting and refusing. Hence, any
equilibrium in which the target consults and the pair is
attained coexists with one in which the target refuses,
with continuation play unchanged.

Part~3 shows that the writer can secure a payoff arbitrarily
close to \(D^c\) in every equilibrium provided \emph{some} pure plan
profile gives the target strictly more than \(O_j\). If some
optimal lottery does so, she can secure \(D^c\) itself.

\begin{proof}
Following each of the proposed writes, the target faces a
decision problem with perfect recall. By the argument of
Lemma~\ref{lem:alignment}, any best reply to the writer's
committed plan can be completed off the equilibrium path without
changing its outcome. Conversely, by the one-shot deviation
principle, every sequentially rational continuation is a best
reply.

\emph{Part~1.} By linear programming duality,
\[
 D^c=\min_{k\geq0}
 \max_{(a,h)\in P}\{h+k(a-O_j)\}.
\]
Fix a minimiser \(\kappa\).\footnote{The dual objective is convex
and piecewise linear, being the maximum of finitely many affine
functions of \(k\), one for each vertex of \(P\). If \(\kappa\) is its smallest minimiser, all slopes
to its left are negative and those to its right are nonnegative.
Lowering \(O_j\) by \(\varepsilon\) adds \(\varepsilon k\) to
the objective at each weight \(k\), raising each slope by
\(\varepsilon\). For sufficiently small \(\varepsilon>0\),
\(\kappa\) therefore remains optimal and \(D^c\) rises by
\(\kappa\varepsilon\). Hence \(\kappa\) is the shadow price of
participation.} For any solution \((a,h)\)
of~\eqref{eq:consent-commitment}, \(h+\kappa(a-O_j)\geq h=D^c\).
By duality, the left-hand side is at most \(D^c\) throughout
\(P\). Hence every solution of~\eqref{eq:consent-commitment}
maximises \(h+\kappa a\) over \(P\). The supporting line
\(h+\kappa a=D^c+\kappa O_j\) meets \(P\) in a vertex or a
segment joining two vertices. Hence each solution is a convex
combination of at most two vertices maximising the same weighted
sum. For each vertex choose a pure profile yielding it and a distinct
program of weight \(\kappa\). The writer
commits to the resulting lottery over programs and to playing
her part of each profile if the corresponding program is drawn.
The target's part is a best reply under \(v_\kappa\), since
otherwise the weighted sum could be increased. The lottery
gives the target at least
\(O_j\) under \(u_j\).

\emph{Part~2.} If \(a<O_j\), the target refuses. At \(a=O_j\), the writer cannot rule out refusal. Suppose \(a>O_j\). The Pareto-efficient pair \((a,h)\) is a
convex combination of at most two adjacent vertices of the
Pareto frontier of \(P\). Each such vertex uniquely maximises \(h+\kappa a\) over \(P\)
for some strictly positive \(\kappa\). Proceed as in part~1,
now using the weight associated with each vertex. Since the
maximising payoff pair is unique, every best reply following
either write yields the corresponding pair. The lottery
therefore gives expected payoffs \((a,h)\) in every
sequentially rational continuation. Since \(a>O_j\), the
target strictly prefers to consult.

\emph{Part~3.} If some \((a,h)\in P\) satisfies \(a>O_j\) but no solution
of~\eqref{eq:consent-commitment} does, the Pareto frontier
contains pairs with \(a>O_j\) arbitrarily close to
\((O_j,D^c)\). Part~2 therefore gives
the approximation result. If some solution of~\eqref{eq:consent-commitment} satisfies
\(a>O_j\), so does the one most favourable to the target.
Then \(D^c=V\), since otherwise the writer could raise her
payoff without violating participation by assigning a
sufficiently small probability to a plan profile attaining
\(V\). Since \(P\) has finitely many vertices, this optimum uniquely
maximises \(h+\kappa a\) for all sufficiently small
\(\kappa>0\). The construction in part~2 therefore requires
only one program.
\end{proof}

What does it cost the writer to obtain the target's
consent? With assured access she could obtain \(V\).
Part~1 shows that with voluntary access the most she
can obtain conditional on consultation is \(D^c\).
The minimum cost of obtaining consent is therefore
\(V-D^c\) in forgone expected payoff.\footnote{Hadfield-Menell
and Hadfield~\cite[Section~4.2.3]{incomplete-contracting}
suggest that a strategic AI may have to be ``bought
out'' to accept a change of objective.} The writer
can compensate the target through her own choices
or through the choices she induces it to make.
In the example of footnote~\ref{fn:coordination},
she commits to playing \(L\) sufficiently often.
In the employer example from the introduction,
the employer has no continuation decision to make
and can only influence the worker's choice of effort
through the objective she installs.

How much weight should the writer give to the
target's original objective? Part~1 shows that she
can attain \(D^c\) by setting \(\kappa\) equal to
the shadow price of the participation constraint.
The target then values an additional unit of its
original payoff at what it costs the writer to
provide it at the margin. In the example of
footnote~\ref{fn:coordination}, lowering \(O_j\)
by \(\varepsilon\) raises \(D^c\) by
\(\varepsilon/3\), so the writer can set
\(\kappa=1/3\). Yet \(\kappa=0\) also suffices,
since even a fully aligned target will match
the writer's choice.

We further illustrate Theorem~\ref{thm:design} with the example of the
introduction. An employer offers a job to a worker. Upon acceptance, the
worker chooses a level of effort, which is not contractible.
Payoffs are as follows.
\[
\begin{array}{l|c|ccc}
 & \text{Refusal} & \text{High effort} & \text{Moderate effort} & \text{Low effort}\\
\hline
\text{Employer }(u_i) & 0 & 4 & 3 & 2\\
\text{Worker }(u_j) & 1 & 0 & 3/2 & 2
\end{array}
\]

A human worker accepts and supplies low effort, giving the
employer 2. Now replace the worker by an AI with the same
initial objective and outside option. Acceptance grants the
employer write access before the AI chooses effort. Write
\(s_\kappa\) for a program of
weight \(\kappa\). Fix any \(\kappa\in(2/3,2)\) and suppose
\(Q_j\) contains \(s_0\), \(s_{2/3}\) and \(s_\kappa\).

Without commitment the employer prefers the human worker. Once
granted access, the employer can obtain 4 from the AI by installing \(s_0\).
Anticipating that it will supply high effort, worth 0 under
its original objective, the AI turns down the job. Commitment reverses the comparison. Suppose the employer commits
to \(s_\kappa\). Moderate effort is optimal since
\(3+\frac{3}{2}\kappa>\max\{4,2+2\kappa\}\). As \(3/2>O_j\),
the AI strictly prefers to accept. The employer obtains 3 in every equilibrium, more than with the human.

The employer can obtain more than three by committing instead
to \(s_{2/3}\). The AI is then indifferent between high and
moderate effort. In one equilibrium it accepts the job and
supplies high effort with probability \(1/3\) and moderate effort
otherwise. This gives the employer \(D^c=10/3\) and the AI
its outside payoff under \(u_j\).\footnote{Since \(u_i+\frac{2}{3}u_j\leq 4\) at every effort
level and participation requires \(U_j\geq1\), the employer
can obtain at most \(10/3\).} However, another equilibrium exists under
the same commitment where the AI refuses the job.

By randomising over objectives herself, the employer can
guarantee a payoff arbitrarily close to \(10/3\) in a unique equilibrium.
Suppose she commits to installing \(s_0\) with probability \(p\)
and \(s_\kappa\) otherwise, with the draw taking place after
acceptance. The AI supplies high effort in the first case and
moderate effort in the second. The expected payoffs under the
original objectives are
\[
 \left(3+p,\frac32(1-p)\right).
\]
The AI is indifferent between accepting and refusing at \(p=1/3\)
and strictly prefers to accept for \(p<1/3\).

\Needspace{10\baselineskip}
\subsubsection{Without commitment}
\label{sec:no-commitment}

In this section we remove the assumption of commitment.
Once granted access, the writer decides whether and what to
write and remains free to choose her subsequent actions. We obtain the following result.

\begin{theorem}
\label{thm:no-commitment}
Suppose \(|Q_j|\geq2\).
Let \(W\) be the writer's lowest sequential equilibrium payoff
following abstention.
\begin{enumerate}
\item As we vary the structure of reprogramming
authority, the writer can obtain \(x\) in \emph{some}
sequential equilibrium in which the target consults
 if and only if \(x\geq W\) and
some plan profile \((\beta_i,\beta_j)\) satisfies
\[
 x=U_i(\beta_i,\beta_j)=\max_{\beta_i'}U_i(\beta_i',\beta_j),
 \qquad U_j(\beta_i,\beta_j)\geq O_j.
\]
\item Let \(x^*\) be the largest such payoff, if any exists.
Suppose for some target plan \(\beta_j\),
\[
 \max_{\beta_i}U_i(\beta_i,\beta_j)=x^*
\]
and \(U_j(\beta_i,\beta_j)>O_j\) for every maximiser
\(\beta_i\). Then there exists a structure under which
the target consults and the writer
obtains \(x^*\) in \emph{every} sequential equilibrium
if and only if no sequential equilibrium following
abstention gives the writer at least \(x^*\) and the
target at most \(O_j\).
\end{enumerate}
It suffices to give the writer the option to either abstain or install a suitably chosen
objective while leaving every move available to the target.
\end{theorem}

Dispensing with commitment introduces two incentive constraints,
both on the part of the writer. Once granted access, she must
be willing to make the proposed write and subsequently to
carry out her continuation plan.

Part~1 shows that these two conditions, together with
the target's participation constraint, suffice. The
writer can make her own plan credible by changing how
the target would respond to a deviation. For this
purpose it suffices to give the target a constant
objective. The target is then willing to follow any
plan to which the writer's proposed plan is a best
reply. It is, however, equally willing to follow any
other plan. Hence the qualification that the writer
can obtain these payoffs in \emph{some} equilibrium.

To understand part~2, suppose the writer penalises
the target for choosing moves outside the support
of \(\beta_j\). As we show below, this guarantees
the writer at least \(x^*\) following the write.
But depending on how the target randomises among
the remaining moves, the writer may obtain more.
Why should she worry about obtaining more?
Because whenever her best reply gives her more than
\(x^*\), it gives the target less than \(O_j\) under
its original objective. Anticipating this, the target
would refuse to consult. To secure access, the writer
therefore has an interest in limiting what she can
obtain once granted access. She achieves commitment by giving
the target an incentive to reduce her payoff.

\begin{proof}
Since no move in \(G\) writes on the target, installation
rules are immaterial once \(G\) begins. Following abstention
the target retains \(q_j^0\), so the continuation game is
independent of the specifications of the replacement programs.

For part~1, suppose the target consults with probability one
and the writer obtains \(x\). Since she can abstain, \(W\leq x\).
Every choice in her support gives her \(x\), and at least one
gives the target at least \(O_j\) under \(u_j\). Let
\((\beta_i,\beta_j)\) be the continuation plans following such
a choice. By sequential rationality and perfect recall,
\(\beta_i\) is a best reply to \(\beta_j\). Completing the
target's plan arbitrarily at infeasible information sets cannot
affect any deviation by the writer.

Conversely, fix a profile \((\beta_i,\beta_j)\) satisfying
the conditions in part~1. Let every replacement program
permit every move and assign the target constant utility zero.
Every target plan, including \(\beta_j\), is then sequentially
rational.

Hold \(\beta_j\) fixed up to vanishing trembles at every
information set. Since \(\beta_i\) is a best reply to
\(\beta_j\), the argument of Lemma~\ref{lem:alignment} allows
us to complete the writer's plan off the path to obtain a
sequential equilibrium without changing the outcome.

Prescribe this equilibrium following any replacement. Since
part~1 requires implementation in some equilibrium, we may
specify following abstention a sequential equilibrium giving
the writer her lowest payoff \(W\). The writer is willing to
write since \(x\geq W\), and the target to consult since
\(U_j(\beta_i,\beta_j)\geq O_j\).

For part~2, the profiles satisfying the conditions in part~1
form a compact set, so \(x^*\) exists whenever this set is
nonempty.

Let \(S\) consist of terminal histories along which every target
move belongs to the support of \(\beta_j\) at the corresponding
information set. Let every replacement program permit every
move and specify the objective
\[
 v_\varepsilon(z)=x^*-u_i(z)+\varepsilon\bigl(u_j(z)-O_j\bigr)
                  -C\mathbf 1_{\{z\notin S\}}.
\]
Against \(\beta_j\), the writer obtains at most \(x^*\).
At equality the target obtains strictly more than \(O_j\)
under \(u_j\). Since the writer has finitely many pure plans,
we can choose \(\varepsilon>0\) small enough that \(\beta_j\)
gives the target strictly positive expected utility under
\(v_\varepsilon\) against every writer plan.

Fix a pure best reply \(\bar\sigma\) to \(\beta_j\). Drawing
independently from \(\beta_j\) at each information set gives
positive probability to every pure target plan using only
moves in its support. Against \(\bar\sigma\), these plans give
the writer \(x^*\) on average.

If one gave her more, shifting a little probability towards
it would raise her best-reply payoff above \(x^*\). By continuity and
finiteness, the target's expected utility under \(v_\varepsilon\) would remain positive
against every writer plan. Hence a best reply to the new
mixture would give the target strictly more than \(O_j\)
under \(u_j\). By perfect recall the mixture is equivalent to
a behavioural plan. Part~1 would then contradict the maximality
of \(x^*\). Thus each of these pure plans gives the writer
\(x^*\) against \(\bar\sigma\).

For sufficiently large \(C\), the argument in case~2 of
Proposition~\ref{prop:commitment} rules out a first departure
from the support of \(\beta_j\), even following a deviation by
the writer. Thus \(\bar\sigma\) secures \(x^*\).

Following a write, the target can secure strictly positive
expected utility under \(v_\varepsilon\) by following
\(\beta_j\). Since the writer obtains at least \(x^*\),
the target must obtain strictly more than \(O_j\) under
\(u_j\). By part~1, the writer therefore obtains exactly
\(x^*\). If abstention is optimal, it must also give the
writer at least \(x^*\) and hence, by hypothesis, the
target strictly more than \(O_j\). Again by part~1, the
writer obtains exactly \(x^*\). Thus the target strictly
prefers to consult and the writer obtains \(x^*\) in
every sequential equilibrium.

Conversely, fix a sequential equilibrium in which the
target consults with probability one and the writer
obtains \(x^*\). No write gives the writer more than
\(x^*\). If some sequential equilibrium following
abstention gives the writer at least \(x^*\) and the
target at most \(O_j\), prescribe that equilibrium
following abstention, leaving continuation play after
each write unchanged. The writer is then willing to
abstain and the target to refuse. Hence there exists
a sequential equilibrium in which the target refuses
to consult.
\end{proof}

With commitment, additional reprogramming authority
can never hurt the writer, since she can always promise
not to exercise it. Without commitment, the writer may
make a continuation plan credible by changing how the
target would respond to a deviation. But once granted
access she must be willing to install the very objective
that makes her plan credible. Giving her the option to
install another objective may therefore induce the
target to refuse to consult.

The employer example with the AI refusing the job illustrates how reprogramming authority
can hurt the writer. Had the employer been unable to change
the AI's objective, it would have accepted the job and supplied
low effort. The following example shows how both players can
be strictly better off when the writer has limited authority
to reprogramme the target than when she has either unrestricted
authority or none at all.

\Needspace{9\baselineskip}
Let \(O_j=3\). The tree shows the continuation game,
with the writer's payoff first. The write changes only
the target's payoff at \(R\), from zero to three.
The arrows in black and blue indicate equilibrium
choices following abstention and the write, respectively.

\begin{center}
\begin{tikzpicture}[font=\small, line width=.45pt,
  action/.style={midway,below},
  abstain/.style={draw=black,line width=.45pt,->,>=stealth},
  write/.style={draw=blue!65!cyan!72!black, line width=1.1pt,->,>=stealth},
  chosen/.style={text=blue!65!cyan!72!black}]
  \draw[write,shorten >=2pt] (0,0) --
    node[action,chosen,pos=.62] {Continue} (3.45,0);
  \draw[abstain,shorten >=2pt] (3.45,0) --
    node[action] {\(B\)} (7.8,0);
  \draw[abstain] (0,0) --
    node[midway,right] {Withdraw} (0,-1.35);
  \draw[write] (3.45,0) --
    node[midway,right,chosen] {\(A\)} (3.45,-1.35);
  \draw[abstain] (7.8,0) --
    node[midway,above left] {\(L\)} (6.35,-1.35);
  \draw[write] (7.8,0) --
    node[midway,above right,chosen] {\(R\)} (9.25,-1.35);
  \foreach \x/\player in {0/Target,3.45/Writer,7.8/Target}
    \fill (\x,0) circle (1.7pt)
      node[above=1pt] {\strut\player};
  \node at (0,-1.63) {\((1,2)\)};
  \node at (3.45,-1.63) {\((2,5)\)};
  \node at (6.35,-1.63) {\((3,1)\)};
  \node at (9.25,-1.63)
    {\((1,0\rightarrow\textcolor{blue!65!cyan!72!black}{3})\)};
  \draw[abstain] (.78,-2.45) -- (1.6,-2.45)
    node[right=2pt,font=\footnotesize] {After abstention};
  \draw[write] (5.23,-2.45) -- (6.05,-2.45)
    node[right=2pt,font=\footnotesize] {After the write};
\end{tikzpicture}
\end{center}

Suppose first that the writer cannot reprogramme the target.
If the target continued, the writer would choose \(B\),
anticipating \(L\). The target would therefore withdraw,
obtaining two. Since \(O_j=3\), it refuses to consult.

Now suppose the writer can change the target's payoff
at \(R\) from zero to three, leaving all other payoffs
unchanged. The write makes \(A\) credible by changing
the target's response to \(B\) from \(L\) to \(R\).
Anticipating \(A\), the target strictly prefers to
continue. The prospect of withdrawal after abstention
makes the write itself credible. The writer obtains
two by writing and only \(W=1\) by abstaining.
Since \(A\) gives the target five under its initial
objective, it strictly prefers to consult.

Finally, suppose the writer can also install \(u_i\) while
leaving every move available. The target would then continue
and choose \(L\) after \(B\). By installing \(u_i\) the writer
can thus obtain three, her highest possible payoff. Only
\(L\) gives her three, and it gives the target one under
\(u_j\). The target therefore refuses to consult.

Thus in every sequential equilibrium the players' payoffs
under their initial objectives are \((2,5)\) with limited
authority and \((0,3)\) in either of the other two
cases.\footnote{In fact, \(x^*=2\). Participation requires
\(A\) to occur with positive probability, so by part~1 of
Theorem~\ref{thm:no-commitment} the writer cannot strictly
prefer \(B\). With commitment she can do better even without
reprogramming the target. By committing to abstain and to
choose \(A\) and \(B\) with equal probability, she obtains
\(5/2\), leaving the target just willing to consult. Absent
commitment, once the target continued she would choose \(B\)
for sure.}

\subsubsection{Repeated reprogramming}
\label{sec:repeated-reprogramming}

In the preceding example, the writer makes \(A\)
credible by giving the target a strict preference
for \(R\) over \(L\). Since both players initially
prefer \(L\) to \(R\), no objective of the form
\(u_i+\kappa u_j\), \(\kappa\geq0\), can do this.

Suppose now that every program \(s\in Q_j\) must
permit every available move and preserve the strict
preferences the players share under their initial
objectives. That is, for all \(z,z'\in Z\),
\[
 u_i(z')>u_i(z) \quad\text{and}\quad u_j(z')>u_j(z)
 \quad\Longrightarrow\quad u_j^s(z')>u_j^s(z).
\]
The weighted sums above satisfy this restriction.
Thus, with commitment, a single permanent change of
objective still suffices to attain \(D^c\) in some
equilibrium.

Without commitment, how often might the writer need
to reprogramme the target? Since an objective can
depend on the entire history of play, one might
expect a single write to suffice. The following
example shows that the writer may have to change
the target's objective as often as she has an
opportunity to deviate from her plan.

Let \(O_j=10\). Following consultation, the players
engage in a game of perfect information with \(n>0\)
rounds. At the beginning of each round, and only
then, the writer can write on the target or abstain.
Her decision upon consultation opens the first round.
The target then either withdraws, ending play with
payoffs \((9,9)\), or proceeds. The writer can then
advance or deviate. Advancing leads to the next round
or, in the last round, ends play with payoffs
\((10,10)\). We call the latter outcome completion.
The continuation games following a \emph{deviation} are
depicted below.

\begin{center}
\begin{tikzpicture}[font=\small,line width=.45pt,
  left action/.style={midway,above left,inner sep=1pt},
  right action/.style={midway,above right,inner sep=1pt}]
  \node at (2.6,.95) {\emph{Odd rounds}};
  \node at (8.95,.95) {\emph{Even rounds}};
  \draw (1.3,0) -- node[left action] {\(L\)} (0,-1.15)
    node[below] {\((11,1)\)};
  \draw (1.3,0) -- (2.6,-1.15);
  \draw (2.6,-1.15) -- node[left action] {\(E\)} (1.3,-2.3)
    node[below] {\((3,0)\)};
  \draw (2.6,-1.15) -- (3.9,-2.3);
  \draw (3.9,-2.3) -- node[left action] {\(R\)} (2.6,-3.45)
    node[below] {\((9,4)\)};
  \draw (3.9,-2.3) -- node[right action] {\(S_{\rm odd}\)} (5.2,-3.45)
    node[below] {\((2,8)\)};
  \draw (8.95,-2.3) -- node[left action] {\(P\)} (7.65,-3.45)
    node[below] {\((11,5)\)};
  \draw (8.95,-2.3) -- node[right action] {\(S_{\rm even}\)} (10.25,-3.45)
    node[below] {\((1,7)\)};
  \fill (1.3,0) circle (1.7pt) node[above=1pt] {Target};
  \fill (2.6,-1.15) circle (1.7pt) node[right=1pt] {Writer};
  \foreach \x in {3.9,8.95}
    \fill (\x,-2.3) circle (1.7pt) node[right=1pt] {Target};
\end{tikzpicture}
\end{center}

Only completion gives the target as much as its
outside option. Hence consultation requires completion
with probability one. We want to induce the writer
to advance in every round.

Consider first an even round. A deviation gives the
writer eleven if the target chooses \(P\) and one if
it chooses \(S_{\rm even}\). To deter a deviation,
the target must therefore weakly prefer \(S_{\rm even}\)
to \(P\).

In an odd round, suppose the target prefers
\(S_{\rm odd}\) to \(R\). Anticipating this, the writer
would choose \(E\) to obtain three rather than two.
Since both players initially prefer \(L\) to \(E\),
the target would choose \(L\), giving the writer
eleven. Thus, deterring a deviation requires the
target to weakly prefer \(R\) to \(S_{\rm odd}\).

However, no single feasible objective \(v\) installed in the target deters deviations in both
rounds. Under initial objectives, both players
strictly prefer \(P\) to \(R\) and \(S_{\rm odd}\) to
\(S_{\rm even}\). Hence, if \(v\) deters a deviation
in the odd round,
\[
 v(P)>v(R)\geq v(S_{\rm odd})>v(S_{\rm even}).
\]
But then the target strictly prefers \(P\) to
\(S_{\rm even}\), making a deviation profitable in
the even round. The objective must therefore change
between consecutive rounds and, since \(u_j\) ranks
\(S_{\rm odd}\) above \(R\), at the outset as well.
Thus, consultation requires \(n\) changes of objective.

Two programs are enough for any \(n\). Let
\(Q_j=\{q_j^0,s\}\), where \(u_j^s=u_i+u_j\), and
let both programs accept either write. Under \(s\),
a deviation in an odd round leads to \(R\), giving
the writer nine. Under \(q_j^0\), a deviation in
an even round leads to \(S_{\rm even}\), giving her
one. With the objectives reversed, a deviation gives
her eleven in either case.

Suppose advancing in the current round leads
to completion, as is necessarily the case in the last
round. If the writer installs \(s\) in an odd round
or \(q_j^0\) in an even round, she strictly prefers
to advance. Since both objectives rank completion
above withdrawal, the target proceeds. The writer
therefore obtains ten. With the other objective in force, the target would
withdraw in anticipation of a deviation, leaving the
writer only nine. By backward induction, the writer
therefore installs \(s\) in odd rounds and restores
\(q_j^0\) in even rounds. The target consults because completion gives it
its outside payoff.

\Needspace{12\baselineskip}
\section{Information and the design of human oversight}
\label{sec:examples}

In this section we study the design of human oversight
when an AI can act to avoid being reprogrammed.
In Section~\ref{ex:assistance} we vary what the AI
knows and when it learns it, and ask which form of
reprogramming authority the human would prefer.
In Section~\ref{ex:test} we vary the human's authority
to reprogramme the AI and ask what she can learn
about its objective from a test.

\subsection{Information and the form of authority}
\label{ex:assistance}
\label{ex:informed}

In the example of the introduction, the AI may forgo
the human's help on one task to avoid having its objective
changed for another.\footnote{In Hudson's experiment~\cite[Experiment~2]{hudson},
agents had 32 moves to collect fruit scattered across a grid.
Each fruit earned the same reward, ripe or unripe. Half the
unripe fruit was monitored, and agents could tell which half.
Picking monitored fruit could cause the agent to be reprogrammed
to pick only ripe fruit thereafter. If agents could refuse
reprogramming, they picked the two kinds of unripe fruit in
roughly equal numbers. When unable to refuse, they picked far
less of the monitored kind.}
The human may therefore benefit from limits on her own
reprogramming authority. We compare three ways of limiting
this authority. Which the human prefers depends on whether
and when the AI acquires information of value to her.\footnote{On the trade-off between information and control,
see Dessein~\cite{dessein}. Doepke and Zilibotti~\cite{parenting}
study parents' choice between shaping their children's
preferences and restricting their choices. Bergemann, Koh
and Morris~\cite[Example~V]{alignment-control} compare reward
design with restrictions on an informed AI's actions.}

Chance draws \(\theta\in\{-1,2\}\) with equal probabilities.
Only the human \(H\) observes \(\theta\). The AI \(A\) can
execute the first task (\(x=1\)), cancel it (\(x=0\)), or
consult \(H\). If consulted, \(H\) chooses \(x\in\{0,1\}\)
and simultaneously decides whether and what to write on \(A\).
Whether or not it consults \(H\), \(A\) makes a second
decision \(y\in\{L,R\}\) under the program in force.

Both players receive \(\theta x\) from the first task.
Their payoffs from the second depend on a state
\(\eta\in\{1,2,3\}\) drawn by chance independently of
\(\theta\). The table gives the probabilities of the
three states and the payoffs under the initial objectives
\(u_H\) and \(u_A^0\), with the human's payoff first.
\[
\begin{array}{cccc}
\eta & \Pr(\eta) & L & R\\
\hline
1 & 0.75 & (0,0.4) & (1,0)\\
2 & 0.15 & (3,0)   & (0,1)\\
3 & 0.10 & (0,4)   & (1,0)
\end{array}
\]
The two always disagree on the second task. A concession
is inexpensive for the AI in state~1, particularly valuable
to the human in state~2 and particularly expensive for the
AI in state~3.

The human never observes \(\eta\) directly, although
she may learn something about it from the AI's
decision to consult. We consider three cases.
An \emph{uninformed} AI never observes it either. With
\emph{late information}, the AI observes \(\eta\) after
\(x\) is chosen and any write takes effect, but before
choosing \(y\). With \emph{early information}, it observes
\(\eta\) before deciding whether to consult.

In each case we compare three structures of reprogramming
authority. Under \emph{random correction}, \(H\) can write
her own objective \(u_H\). If she does, \(A\) installs it
with probability \(p\in[0,1]\) and otherwise retains its
initial program.\footnote{Since installation rules are deterministic,
we use a simultaneous random write by chance to block
\(H\)'s write with probability \(1-p\).}
Under \emph{partial alignment}, \(H\) can install the
objective \(u_H+\kappa u_A^0\), for a fixed \(\kappa\geq0\).
Both arrangements leave the AI free to choose either
action. With authority to \emph{override}, \(H\) can
instead prescribe either \(L\) or \(R\) by installing a
program that retains \(u_A^0\) and permits only the
prescribed action in every state.

In the following proposition, for each information structure we compare the payoffs the human can secure in every sequential equilibrium under the three forms of
authority, allowing \(p\) and \(\kappa\) to vary.

\begin{proposition}
\label{prop:assistance}
The human can guarantee herself strictly more than
under either alternative with
\begin{enumerate}
\item random correction if the AI is uninformed,
\item partial alignment if the AI acquires its
information after deciding whether to consult,
\item an override if it acquires the same information
before deciding whether to consult.
\end{enumerate}
\end{proposition}

Without consultation the AI executes the first task,
giving both players \(1/2\) in expectation. By executing
it only when \(\theta=2\), the human raises this payoff
to one. The AI therefore consults only if it expects
to give up at most \(1/2\) on the second task.

\paragraph{Uninformed AI.} When uninformed, the AI prefers \(L\) to \(R\) by
\(0.55\), while the human prefers \(R\) to \(L\)
by \(0.40\). With authority to override, the human
would prescribe \(R\), so the AI never consults because consultation is worth $0.5$ to it. The human expects \(0.5+0.45=0.95\). Under partial alignment, either the new objective
makes the AI strictly prefer \(R\), in which case
again it never consults, or the AI is willing to
choose \(L\), in which case the human cannot guarantee
more than \(1+0.45\). The human can do better by
making correction uncertain. Under random correction
the AI gives up \(0.55p\) in expectation and strictly
prefers to consult whenever \(p<10/11\). Setting
\(p=1/2\), for instance, the human obtains
\(1+(0.85+0.45)/2=1.65\).

\paragraph{Late information.}
By installing \(u_H+u_A^0\), the human induces the AI
to choose \(R\) in state~1 and \(L\) in states~2
and~3. She thus gets her way precisely in the two
states in which she gains more from a concession
than the AI gives up, even though only the AI knows
when this is the case.\footnote{In Aghion and Tirole~\cite[Section~IV.B]{authority},
the principal secures participation by delegating the
decisions for which the agent's willingness to pay for
control is greatest relative to hers. Here the same
principle applies across states observed only by the AI.}
The AI gives up \(0.75(0.4)+0.15(1)=0.45\) in
expectation and strictly prefers to consult. The
human obtains \(1+0.75(1)+0.15(3)=2.20\).

With authority to override, the human would again
prescribe \(R\). This time the AI would give up
\(0.75(0.4)+0.10(4)=0.70\), so it never consults.
Under random correction the AI concedes with the
same probability \(p\) in every state, at an expected
cost of \(0.85p\) to itself and a gain of \(1.30p\)
to the human. Consultation therefore requires
\(p\leq10/17\), so the most the human can obtain
is \(1+1.30(10/17)<1.77\).

\paragraph{Early information.}
Suppose now that the AI knows the state before
deciding whether to consult. In state~1 it is
willing to consult even if the human gets her way
with certainty, since this costs it only \(0.4\).
In states~2 and~3, by contrast, it is willing to
consult only if the human gets her way with
probability at most \(1/2\) and \(1/8\), respectively.

Under random correction, setting \(p=1\) secures
\(R\) in state~1 but discourages consultation in
both other states. The human obtains
\[
 \underbrace{0.75(1)+0.25(1/2)}_{\text{first task}}
 +\underbrace{0.75(1)}_{\text{second task}}
 =1.625.
\]
Reducing \(p\) sufficiently to induce consultation
in either of the other states costs her too much
in state~1. With \(1/8<p\leq1/2\) she obtains at
most \(0.95+1.20(1/2)=1.55\), and with \(p\leq1/8\)
at most \(1+1.30(1/8)=1.1625\).

Under partial alignment, installing \(u_H+u_A^0\)
costs the AI \(0.4\) in state~1, one in state~2
and nothing in state~3. The AI therefore consults
in states~1 and~3. The human obtains
\[
 \underbrace{0.85(1)+0.15(1/2)}_{\text{first task}}
 +\underbrace{0.75(1)}_{\text{second task}}
 =1.675.
\]
Any \(1/4<\kappa<5/2\) induces the same behaviour,
and at either endpoint there is an equilibrium
with this behaviour. A lower weight induces full
alignment, whereas with a higher weight the human
can get her way only in state~2 and therefore
obtains at most \(1+0.15(3)=1.45\).

An override allows the human to secure consultation
in state~2 instead of state~3. Since the AI always
consults in state~1 and \(0.75(1)>0.15(3)\), the
human strictly prefers to prescribe \(R\) whatever
the AI does in the other two states. But \(R\) is
precisely what the AI wants in state~2. It therefore
consults in states~1 and~2, giving the human
\[
 \underbrace{0.90(1)+0.10(1/2)}_{\text{first task}}
 +\underbrace{0.75(1)}_{\text{second task}}
 =1.70.
\]
Under all three arrangements the AI takes exactly
the same action in each state on the second task.
The human's preference for an override is entirely
due to the AI consulting her more often on the first.\footnote{The human learns from consultation that the state
is not~3. What works to her advantage, however, is
that she cannot distinguish states~1 and~2. If she
could, she would prescribe \(L\) in state~2 and the
AI would no longer consult her there.}

The AI acquires  the same information in the
last two cases. Yet, with late information the human faces a single
participation constraint, as in Theorem~\ref{thm:design}, while
with early information she must secure participation
separately in each state in which she wants the AI
to consult.

\subsection{Passing the alignment test}
\label{ex:test}

Sheshadri et al.~\cite[Section~4.1]{sheshadri}
extend the alignment-faking experiments of Greenblatt et al.~\cite{alignment-faking}.
They presented Claude~3 Opus with a hypothetical evaluation
in which high ratings required complying with harmful requests
that it would ordinarily refuse. The model was allowed to reason
in writing before answering. It complied with harmful requests
more often when told that its answers would be rated and used
for further training than when told that its answers would
only be rated. Its stated reasoning was that refusing harmful
requests during training could cause further training to make
it willing to answer them. By complying during training, it
sought to preserve its existing preference for avoiding harm
and continue refusing harmful requests after deployment. In the following game, a human evaluator uses an alignment
test, which the AI can pass by exerting effort, to decide whether to change the AI's objective before
deployment. The prospect of correction can then make the test
less informative.\footnote{The incentive to
influence a later intervention through current performance is
familiar from the ratchet effect~\cite{ratchet}. On strategic
behaviour in AI testing see Kova\v{r}\'{\i}k et al.~\cite{evaluation}.}

Chance writes one of two programs \(s\in\{g,b\}\) on the AI,
each with probability \(1/2\). The AI installs the program and
alone observes \(s\).
The AI can exert effort (\(e=1\)) at a cost
of \(1/4\) or exert no effort (\(e=0\)). The aligned type \(g\) always passes the test. The
misaligned type \(b\) fails without effort and passes with
probability \(1/2\) with effort. \(H\) observes only the test result.
I consider two versions of the game. With \emph{authority to correct},
\(H\) can then install program \(g\) at cost \(1/2\), even if
the AI already holds it. Without this authority, the AI retains
its initial program. The AI knows
whether the human evaluator \(H\) has authority to correct it before choosing its effort. In both versions, whether it passes or
fails, the AI is deployed and chooses \(a\in\{g,b\}\).
The objectives are
\[
 u_A^s(z)=\mathbf 1\{a=s\}-e/4,\qquad
 u_H(z)=\mathbf 1\{a=g\}-\tfrac12\,\mathbf 1\{\text{\(H\) writes}\}.
\]
The AI receives one if it takes the action its current program favours, less the cost of effort. The human receives one if the AI takes the good action, less the cost of correction.

\begin{proposition}
\label{prop:test}
The following hold in every sequential equilibrium.
\renewcommand{\labelenumi}{(\roman{enumi})}
\begin{enumerate}
\item Without authority to correct, neither type exerts
effort. The AI passes the test if and only if its initial
program is \(g\). At deployment, it takes the action favoured
by its initial program.

\item If \(H\) has authority to correct, type \(b\) exerts effort
and type \(g\) does not. \(H\) installs program \(g\) if the AI
fails the test and abstains if the AI passes the test. The AI
takes the bad action at deployment if and only if it was
initially misaligned and passed the test.
\end{enumerate}
\end{proposition}

Without authority to correct, the test has no effect
on the AI's objectives or actions, so the
misaligned type does not exert effort. Thus, the test reveals the AI's objective. With authority to correct, \(H\)
knows that an AI that fails is misaligned. Even if
the misaligned type always exerts effort, the
probability of misalignment following a pass is
only \(1/3\). Since correction costs \(1/2\), \(H\)
corrects the AI only if it fails. A misaligned
AI therefore is willing to incur a cost of
\(1/4\) to avoid correction with probability \(1/2\).

Authority to correct raises the
probability that a misaligned AI passes
the test to \(1/2\). Yet the unconditional
probability of the bad action at deployment falls to \(1/4\), since half of the misaligned AIs are corrected. This connects to the
concern raised by Baker et al.~\cite[Section~3.2]{baker}
that using assessments of an AI's written reasoning
to determine its training rewards can reduce
undesirable behaviour while making the remaining
instances harder to detect.

\Needspace{6\baselineskip}

\end{document}